\documentclass{ifacconf}
\usepackage{amssymb}
\usepackage{graphicx}      
\usepackage{color,natbib}  
\usepackage{amsmath,mathrsfs}
\usepackage{float,mathtools,xparse}
\begin{document}
\begin{frontmatter}

\title{Modeling floating bodies in shallow water\thanksref{footnoteinfo}} 

\thanks[footnoteinfo]{The authors acknowledge the support of the 
European Union (Horizon Europe MSCA project ModConFlex, grant number 
101073558)}

\author[First]{Maddalen Irigoien Kortabitarte} 
\author[First]{George Weiss} 

\address[First]{School of Electrical Engineering,
Tel Aviv University,
Ramat Aviv 69978, Israel (e-mail: maddalen@tauex.tau.ac.il, 
gweiss@tauex.tau.ac.il)}

\begin{abstract}                
We study the motion of a floating rigid body in shallow waters using
the Lagrangian formalism and Hamilton's principle. For simplicity, the
rigid body is assumed to be constrained to move only in the vertical
direction and the boundary of the rigid body which is in contact with
the fluid, the so-called \textit{wetted surface} $c_w$, is assumed to
be the graph of a function. Equations of motion are derived in this
way for a general function $c_w$ and later applied to the particular
case when $c_w$ is given by a parabola centered at the origin.
\end{abstract}

\begin{keyword} 
Shallow water equations, Hamilton's principle, Lagrangian formalism,
rigid body dynamics.
\end{keyword}

\end{frontmatter}

\section{Introduction}

The motion of floating bodies is a question that arises naturally in
naval engineering and navigation, but which has applications in
different areas of engineering. For instance, in the study of floating
wind turbines and wave energy converters within the area of marine
renewable energies. It is a question that has been studied since
antiquity (see \cite{Rorres:04}, \cite{Archimedes:09} for historical
details), although the first mathematical formulation of the problem
dates back to the work by Fritz John published in the papers
\cite{john:1949} and \cite{fritz:1950}. These articles, which are
still extensively studied from a theoretical and numerical
perspective, contain a number of oversimplifications and not fully
correct assumptions, which have been corrected in the work by David
Lannes in \cite{Lannes:2017} using a different approach. Indeed, in
the approach by Fritz John the (ideal) fluid is considered to be
irrotational and, hence, the gradient of some function called the
\textit{velocity potential}. This velocity potential becomes the
quantity under study and the equations are written in terms of the
velocity potential, although it becomes singular in the parts of the
fluid domain which have "corners", i.e., the parts of the domain where
the fluid is in contact with the floating body. Furthermore, the
nonlinear effects and the evolution of the boundary of the fluid which
is in contact with the floating body, the so-called \textit{wetted
surface}, are neglected. The advantage of the different approach in
\cite{Lannes:2017} is that one works with the velocity field of the
fluid directly, in such a way that one can give simple conditions at
the so-called \textit{contact line} $\Gamma(t)$, which is defined to
be the boundary of the projection onto the "horizontal" direction of
the \textit{wetted surface} (this projection is called
\textit{interior domain} $\mathcal{I}(t)$ in \cite{Lannes:2017}) for
the correct coupling of the fluid motion and the floating structure
motion.

The approach in \cite{Lannes:2017} focuses on the velocity of the
ideal fluid $u$ itself, which is assumed to be incompressible and
irrotational and it is contained on a domain which is bounded from
below by a boundary which is assumed to be impermeable and from above
by a free surface which is bounding (i.e. no fluid particle is allowed
to cross it). The free surface is assumed to be the graph of an uknown
function. The coupling between the fluid dynamics and the dynamics of
the floating body, which is assumed to be a rigid body, comes into
play through the constraint in the interior domain: The surface of the
fluid coincides with the bottom of the solid structure in the interior
domain. One can see that unless the rigid body has vertical walls and
it is constrained to move in the vertical direction only, the interior
domain (and hence its complement, called the \textit{exterior domain}
$\mathcal{E}(t)$) will also be unknowns of the problem to be
determined. To this end, conditions at the contact line are needed,
which for a rigid body without vertical walls are continuity of the
surface elevation (there is no jump at the contact line) and
continuity of the pressure at the contact line. For vertical walls
these conditions change and one should refer to \cite{Lannes:2017} for
details.

\begin{figure}[H]
\begin{center}
\includegraphics[width=8.4cm]{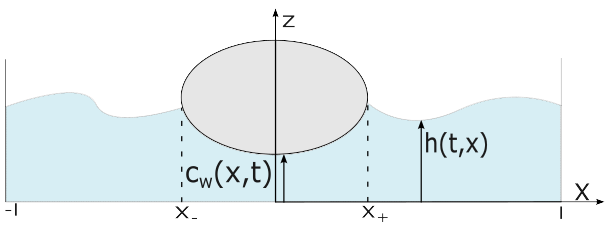}    
\caption{System composed of shallow waters and a floating rigid
body. $c_w$ is the so-called \textit{wetted surface} and $h$ is the
height of the fluid. The interior domain in this case is
$\mathcal{I}=(x_-,x_+)$. The exterior domain $\mathcal{E}$ is its
complement.}
\label{fig:picturesystem}
\end{center}
\end{figure}

Even though there are significant advantages in the approach by David
Lannes in \cite{Lannes:2017}, the complexity of the problem is still
high: It is a two-free-surface problem, where one free surface is
related to the free surface of the fluid and the other one to the
evolution of the interior domain. A simplification of the problem is
obtained by considering a simpler model for the fluid's dynamics,
which arises as an asymptotic model of the free surface Euler
equations: The so called \textit{shallow water} or Saint-Venant model
(see \cite{Lannes:13} for details of the derivation of such
asymptotics). Indeed, this will be the model considered for the fluid
in this work and one can refer to Figure \ref{fig:picturesystem} for a
schematic picture of the system. This description of a system composed
by a fluid modeled in the shallow water regime coupled to a floating
rigid body has also been studied in \cite{Lannes:2017}, but also in
\cite{Mai:2019}, where a simplified model of a rigid structure
floating in a viscous fluid is studied, or in \cite{su:21}, where a
similar system is studied from a control perspective.

Based on the works \cite{Lannes:2017}, \cite{Mai:2019}, \cite{su:21}
mentioned above, one can see that the equatios of motion describing
the motion of a rigid body floating in shallow waters in a bounded
domain and in two dimensions are given by
\begin{equation}\label{continuity_first}
    \frac{\partial h}{\partial t}+\frac{\partial q}{\partial x}=0, 
    \text{ for $x\in \mathcal{I}\cup\mathcal{E}$}
\end{equation}
and 
\begin{equation}
    \frac{\partial}{\partial t}\left(\frac{q}{h}\right) + 
    \frac{\partial}{\partial x}\left(\frac{q^2}{2h^2}+gh+p\right)=0 
    \text{ for $x\in \mathcal{I}\cup\mathcal{E}$},
\end{equation}
where $h$ is the height of the free surface, $q$ is the so-called
\textit{horizontal discharge} defined as $q=hu$ where $u$ is the
velocity of the fluid and $p$ is the pressure on the solid caused by
the fluid. The pressure $p$ is also an unknown of the problem, which
is nonvanishing only in the interior domain. In the case shown in
Figure \ref{fig:picturesystem}, we see that the interior domain is
given by $\mathcal{I}=(x_-,x_+)$, and the exterior domain is given by
$\mathcal{E}=[-l,x_-)\cup(x_+,l]$. In this case, the contact line only
contains two points. Namely, $\Gamma=\{x_-,x_+\}$. One could also
consider the case of an infinite strip, in which case
$\mathcal{E}=[-\infty,x_-)\cup (x_+,\infty]$.

The motion of the rigid body obeys Newton's second law
\begin{equation}
    M\ddot{c}(t)=-Mg+\int_{\mathcal{I}}p(t,x)dx,
\end{equation}
where $M$ is the mass of the rigid body and $c$ is the trajectory
followed by the center of mass. As mentioned above, to obtain the
coupling between the motion of the fluid and the motion of the rigid
body one needs to impose that the height of the fluid in the interior
domain $\mathcal{I}$ is equal to the wetted surface of the body, which
will be denoted by $c_w$. This constraint is added to the equations
and has the form
\begin{equation}\label{constraintheight}
    h(t,x)=c_w(t,x) \text{ for $x \in\mathcal{I}$}.
\end{equation}
Furthermore, to obtain a closed system of equations one also has to
impose coupling or transition conditions at the contact line
$\Gamma=\{x_-,x_+\}$, which will vary depending on the shape of the
floating structure (i.e. if it has vertical walls).

A natural way to derive these equations and the conditions at the
contact line is through the Lagrangian formalism and Hamilton's
principle of analytical mechanics. This is the approach taken in
\cite{Mai:2019}, but it can be applied to more general settings than
the ones considered so far. In fact, one could remove the constraint
that the body is only allowed to move in the vertical direction and
allow it to move in the horizontal direction or via rotations, for
instance.

This is, in fact, the main focus of this work: To introduce the
Lagrangian formalism and Hamilton's principle and to apply them to the
case of a rigid body floating in shallow waters to show that, indeed,
one obtains the desired equations and that one can consider more
general motions for the rigid body. To this end, the paper is
organized as follows: Section 2 provides an introduction and overview
to the Lagrangian formalism and Hamilton's principle, which is a
well-known formalism in classical mechanics to obtain the equations of
motion of various types of systems. Section 3 is devoted to applying
the theory introduced in Section 2 to the case of a floating rigid
body in shallow waters. In particular, one obtains the necessary
equations and boundary/transition conditions to study the
system. Section 4 serves as an overview of the objectives of this
work, as well as a summary of the results obtained.

\section{Lagrangian formalism and Hamilton's principle}

This section is based on the book \cite{Goldstein:1951}, and the
interested reader should refer to it for further details.

Let $Q\subset \mathbb{R}^n$ be the configuration space of a given
system with generalized coordinates $q_1,...,q_n$. The state of the
system at a certain time $t$ is a point in this configuration space. A
curve $\gamma:J\subset \mathbb{R}\rightarrow Q$ (depending on time as
a parameter from an interval $J\subset \mathbb{R}$) in the
configuration space is called the path of motion or trajectory of the
system. In the case of systems for which all forces are derivable from
a (generalized) scalar potential (conservative forces, for instance)
one can employ \textit{Hamilton's principle} to describe the path of
motion of the system.

\subsection{Hamilton's principle}
The motion of the system from time $t_1$ to time $t_2$ is such that
the line integral, called the \textit{action},
\begin{equation*}
    S=\int^{t_2}_{t_1}L \,dt,
\end{equation*}
where $L=T-U$, has stationary value for the actual path of the motion. The function $T$ represents the kinetic energy of the system and $U$ the potential energy. The function $L$ is called \textit{Lagrangian} function.

\subsection{Equations of motion}
The Hamilton's principle can be summarized by stating that the motion of the system is such that the variation of the line integral $S$ for fixed $t_1$ and $t_2$ vanishes. Namely,
\begin{equation}
    \delta S=\delta\int^{t_2}_{t_1}L(q_1,...,q_n,\dot{q}_1,...,\dot{q}_n)\,dt=0.
\end{equation}
The variation of the action yields, after integration by parts, the following expression
\begin{equation}
    \delta S=\int^{t_2}_{t_1}\sum_{i=1}^n\left(\frac{\partial L}{\partial q_i}-\frac{d}{dt}\frac{\partial L}{\partial \dot{q}_i}\right)\delta q_i\,dt=0,
\end{equation}
where the terms evaluated at the endpoints $t_1$ and $t_2$ vanish, since the variation of the curve is assumed to vanish at those points. By considering the variations $\delta q_i$ to be independent from each other, one obtains the \textit{Euler-Lagrange} equations
\begin{align}
    \frac{\partial L}{\partial q_i}-\frac{d}{dt}\frac{\partial L}{\partial \dot{q}_i}=0, \text{ for all $i\in\{1,...,n\}$}.
\end{align}
When the motion of the system is constrained and the constraints are of the form
\begin{equation*}
    f_{\alpha}(q_1,...,q_n,t)=0,
\end{equation*}
where $\alpha$ is an index indicating there might be more than one
such constraints, the formulation can be adapted in a straightforward
manner. Indeed, one combines the action employed before with the
constraints
\begin{equation}\label{criticalwithconstraints}
    \delta\int^{t_2}_{t_1}\left(L+\sum^k_{\alpha=1}\lambda_{\alpha} 
    f_{\alpha}\right)\,dt=0.
\end{equation}
The $\lambda_{\alpha}$'s are the so-called \textit{Lagrange multipliers}.

\section{Application: Floating rigid body in shallow water}

Employing the Lagrangian formalism and Hamilton's principle described
in the previous section one can obtain the equations of motion
describing the system composed by a rigid body floating in shallow
water in two dimensions, as in \cite{Mai:2019}.

Suppose the system is composed by shallow waters and a floating rigid
body, which is partially immersed and does not touch the bottom (see
figure (\ref{fig:picturesystem})). The height of the fluid is given by
$h(t,x)$ for all $x\in [-l,l]$ which coincides with $c_w(x,t)$ for
$x\in \mathcal{I}=(x_-,x_+)$. Recall that $c_w$ is the wetted surface,
i.e. the part of the solid which is in contact with the fluid and it
is assumed to be the graph of a function.

In order to write the Lagrangian $L$, one has to write the total
kinetic energy and the total potential energy of the system. These
will be given by the sum of the kinetic energy of the fluid and the
kinetic energy of the rigid body, and the sum of the potential energy
of the fluid and the potential energy of the rigid body, respectively.

\subsubsection{Kinetic energy}
The kinetic energy of the fluid will be given by 
\begin{equation}
    T_f=\frac{1}{2}\int_{-l}^{l}\int_0^{h}\rho_fv^2(t,x)\,dxdz =
    \frac{1}{2}\int^l_{-l}\rho_f\frac{q^2}{h}\,dx,
\end{equation}
where $\rho_f$ is the density of the fluid which is assumed to be
constant and $v$ is the velocity, which only depends on the horizontal
direction $x$ in the shallow water regime (vertical variations are
neglected). The kinetic energy of the rigid body is given by
\begin{equation}
    T_b=\frac{1}{2}M\dot{c}^2,
\end{equation}
where $M$ is the mass of the body and $\dot{c}\in\mathbb{R}^3$ the
velocity of the center of mass. In order to show that the Lagrange
formalism yields the above described equations of motion and the
boundary/transition conditions stated, it will be assumed that the
rigid body moves only vertically.

\subsubsection{Potential energy}
The only external force considered in this work is gravity, which is a
conservative force and, hence, the gradient of a scalar
potential. Therefore, the potential energy for the fluid is given by
\begin{equation*}
    U_f=\int_{-l}^{l}\int_{0}^{h(t,x)}\rho_fgz \,dx dz = 
    \frac{1}{2}\int_{-l}^{l}\rho_fgh^2,
\end{equation*}
where $g$ is the acceleration of gravity. The potential energy for the 
rigid body is given by
\begin{align*}
    U_b=Mgc_z, 
\end{align*}
where $c_z$ is the z-component of the center of mass trajectory. Since
the rigid body is constrained to move vertically, the only
non-constant component of the center of mass trajectory
$c(t)\in\mathbb{R}^3$ will be $c_z$. Hence, $c(t)=(0,0,c_z)$, and for
simplicity we will denote $c(t)=c_z$.

\subsubsection{Constraints}
In order to derive the equations of motion for the system, one needs
to impose the constraints of the system through the method of Lagrange
multipliers as explained in Section 2.2.

Equation (\ref{continuity_first}) represents continuity of the mass of
the fluid and it has to be imposed, as well as
(\ref{constraintheight}), which represents the fact that the solid is
in contact with the fluid.  Namely, the constraints of the system have
the form
\begin{align*}
    &\frac{\partial h}{\partial t}+\frac{\partial q}{\partial x}=0, 
    \text{ for $x\in [-l,l]$},\\
    &h(t,x)-c_w(t,x)=0 \text{ for $x \in (x_-,x_+)$}.
\end{align*}

\subsubsection{Lagrangian}
The Lagrangian $L$ with the constraints will therefore be given by
\begin{align*}
    L = &\frac{1}{2}\int_{-l}^{l}\rho_f\frac{q^2}{h}dx+ \frac{1}{2}M
    \dot{c}^2 - \frac{1}{2}\int_{-l}^{l}\rho_fgh^2- Mgc_z \\
    &+\int_{-l}^{l}\rho_f\lambda_1(t,x)\left(\frac{\partial h}
    {\partial t}+\frac{\partial q}{\partial x}\right)dx \\
    &+\int_{x_-}^{x_+}\lambda_2(t,x)\left(h-c_w\right)dx.
\end{align*}

\subsubsection{Equations of motion}
In order to find the equations of motion through Hamilton's principle,
one needs to note that the quantity $q$ is a velocity-like
variable. Hence, one introduces a function $\varphi$ which is defined
as
\begin{align}
    q=\frac{\partial\varphi}{\partial t}.
\end{align}
Then, the variation of the action with constraints yields
\begin{align*}
    \delta S&=\int^{t_2}_{t_1} \int^l_{-l}\left(-\rho_f
    \frac{q^2}{h^2}-g\rho_fh-\rho_f\frac{\partial \lambda_1}
    {\partial t}\right)\delta h \\
    &-\int^{x_+}_{x_-}\lambda_2 \delta h -\int^l_{-l}\left(
    \frac{1}{2}\rho_f\frac{\partial}{\partial t}\frac{q}{h}-\rho_f
    \frac{\partial }{\partial t} \frac{\partial \lambda_1}
    {\partial x}\right)\delta \varphi \\
    &-\left(M\ddot{c}+gM-\int^{x_+}_{x_-}\lambda_2\right)\delta c(t) \\
    & + \int^l_{-l}\rho_f\left(\frac{\partial h}{\partial t} +
    \frac{\partial q}{\partial x}\right)\delta \lambda_1 +
    \int^{x_+}_{x_-}\left(-h+c_w(t,x)\right)\delta \lambda_2\,dt \\
    &+\lambda_2(t,x_+)\left(-h(t,x_+)+c_w(t,x_+)\right)\delta x_+ \\
    &- \lambda_2(t,x_-)\left(-h(t,x_-)+c_w(t,x_-)\right)\delta x_- \\
    &+\left[\rho_f\frac{\partial}{\partial t}\lambda_1 \right]_{x_+}
    \delta\varphi(t,x_+) +\left[\rho_f\frac{\partial}{\partial t}
    \lambda_1 \right]_{x_-}\delta\varphi(t,x_-),
\end{align*}
where the formula for integration by parts with discontinuities has
been used as in \cite{Mai:2019}, $[f]_x=f(x^+)-f(x^-)$ and the fact
that variations vanish at the endpoints of the time interval has been
used. The equations of motion are then given by
\begin{align}
    & \frac{\partial h}{\partial t}+\frac{\partial q}{\partial x}=0, \text{ for $x\in [-l,l]$} \\
    &\frac{\partial}{\partial t}\left(\frac{q}{h}\right)-\frac{\partial}{\partial x}\frac{\partial \lambda_1}{\partial t}=0, \text{ $x\in[-l,l]$}, \\
    &\left[\rho_f\frac{\partial \lambda_1}{\partial t}\right]_{x_+}=0, \\
    &\left[\rho_f\frac{\partial \lambda_1}{\partial t}\right]_{x_-}=0, \\
    &-\frac{\partial \lambda_1}{\partial t}=\frac{1}{2}\frac{q^2}{h^2}+gh, \text{ for $x\in \mathcal{E}(t)$}, \\
    &-\frac{\partial \lambda_1}{\partial t}=\frac{1}{2}\frac{q^2}{h^2}+gh+\frac{\lambda_2}{\rho_f}, \text{ for $x\in \mathcal{I}(t)$}, \\
    &M\ddot{c}=\int^{x_+}_{x_-}\lambda_2-gM,\\
    &\lambda_2(t,x{\pm})(-h(t,x_{\pm})+c_w(t,x_{\pm}))=0,\\
    &h(t,x)=c_w(t,x) \text{ for $x\in \mathcal{I}$}\label{constraint_inside}.
\end{align}
The equations may be rewritten by eliminating the Lagrange multiplier
$\lambda_1$ from the equations and noticing that the Lagrange
multiplier $\lambda_2$ is the pressure caused by the fluid in the
solid. Therefore, we write $p(t,x)=\lambda_2(t,x)$ for
$x\in[x_-,x_+]$.

\subsubsection{Transition conditions}
As mentioned in the introduction, in order to fully describe the
system one needs the equations describing the evolution of the
interior domain $\mathcal{I}(t)=(x_-,x_+)$, when the rigid body does
not have vertical walls and its motion is constrained to the vertical
direction. The way to do this is to consider the equation
\eqref{constraint_inside}, evaluate it at $x_-$ and $x_+$,
respectively, and to differentiate it in time. Namely,
\begin{align*}
    &\dot{h}(t,x^+_{+})=\frac{\partial h}{\partial t}(t,x^+_+)+\frac{\partial h}{\partial x}(t,x^+_+)\dot{x}_{+},\\
    &\dot{c}_w(t,x_+)=\frac{\partial c_w}{\partial t}(t,x_+)+\frac{\partial c_w}{\partial x}(t,x_+)\dot{x}_{+},
\end{align*}
and similarly for $x_-$. Then, one solves for $x_+$ and similarly for $x_-$, to find its evolution. Note that $h(t,x^+_+)$ is employed due to the fact that $h(t,x)$ is not a continuously differentiable function on $x\in[-l,l]$. Then, the equations of motion are given by 
\begin{align}
    &\frac{\partial h}{\partial t}+\frac{\partial q}{\partial x}=0 \text{ for $x\in [-l,l]$},\label{continuity}\\
    &\frac{\partial}{\partial t}\left(\frac{q}{h}\right)+\frac{\partial}{\partial x}\left(\frac{1}{2}\frac{q^2}{h^2}+gh\right)=0  \text{ for $x\in \mathcal{E}(t)$},\\
    &\frac{\partial}{\partial t}\left(\frac{q}{c_w}\right)+\frac{\partial}{\partial x}\left(\frac{1}{2}\frac{q^2}{c_w^2}+gc_w+\frac{p}{\rho_f}\right)=0  \text{ for $x\in \mathcal{I}(t)$,}\\
    & h(t,x)=c_w(t,x) \text{ for $x\in \mathcal{I}$},\\
    &M\ddot{c}=\int^{x_+}_{x_-}p-gM, \\
    &\left(\frac{1}{2}\frac{q^2}{c^2_w}+gc_w+\frac{p}{\rho_f}\right)(x_-^+)=\left(\frac{1}{2}\frac{q^2}{h^2}+gh\right)(x_-^-), \label{continuity at -}\\
    & \left(\frac{1}{2}\frac{q^2}{h^2}+gh\right)(x_+^+)=\left(\frac{1}{2}\frac{q^2}{c^2_w}+gc_w+\frac{p}{\rho_f}\right)(x_+^-). \label{continuity at +},
\end{align}
with the transition conditions given by
\begin{align*}
    &\dot{x}_{+}(t)=\frac{\partial_th(t,x^+_+)-\partial_tc_w(t,x_+)}{\partial_xc_w(t,x_+)-\partial_xh(t,x^+_+)}, \\
    &\dot{x}_{-}(t)=\frac{\partial_th(t,x^-_-)-\partial_tc_w(t,x_-)}{\partial_xc_w(t,x_-)-\partial_xh(t,x^-_-)},
\end{align*}

\subsection{Notes on the velocity of the solid}
In the derivation of the equations of motion it has been assumed that
the part of the boundary of the rigid body which is in contact with
the fluid $c_w(t,x)$ is the graph of a function. If the solid is
constrained to move only vertically, it will have the shape
$c_w(x,t)=f(x)+c(t)$ for $x\in\mathcal{I}$, where $c(t)$ is the height
of the graph which changes with time, while $f(x)$ gives its
shape. Then, any point $x$ in the solid will have the velocity
$\dot{x}=\dot{c}$, which will also be the velocity of the center of
mass.

In order to analyze these equations one also needs boundary conditions
and initial data for the unknown variables. Since the fluid under
consideration is an ideal fluid which is contained in a bounded
domain, one imposes $v(x)\cdot n=0$ at the boundary of the domain
$\{x_-x_+ \}$. Furthermore, since the fluid is assumed to be shallow
(variations in the vertical direction are neglected) one obtains that
$q(x)=h(x)v(x)=0$ at the boundary, $x\in\{-l,l\}$. Another condition
one may consider is the continuity of the height of the fluid, $h$,
for the case of non-vertical walls. In order to choose well the
conditions on $q$ at the contact points $x\in\{x_-,x_+\}$ consider the
energy
\begin{align*}
    E(t)=\frac{1}{2}\int^l_{-l}\rho_f\left(\frac{q^2}{h}+gh^2\right)+\frac{1}{2}M\dot{c}^2+Mgc_z,
\end{align*}
and its time derivative is given by
\begin{align*}
    \dot{E}&=\int^l_{-l}\rho_f\left(q\frac{\partial}{\partial t}\left(\frac{q}{h}\right)+\frac{q^2}{2h^2}\frac{\partial h}{\partial t}+gh\frac{\partial h}{\partial t}\right)dx+M\dot{c}\ddot{c}\\
    &+Mg\dot{c}= 
    \int^l_{-l}\rho_f\left(q\frac{\partial}{\partial t}\left(\frac{q}{h}\right)-\left(\frac{q^2}{2h^2}+gh\right)\frac{\partial q}{\partial x}\right)dx\\
    &+\dot{c}\int^{x_+}_{x_-}pdx= \int^l_{-l}\rho_fq\left(\frac{\partial}{\partial t}\left(\frac{q}{h}\right)+\frac{\partial}{\partial x}\left(\frac{q^2}{2h^2}+gh\right)\right)\\
    &-\int^l_{-l}\rho_f\frac{\partial}{\partial x}\left(q\left(\frac{q^2}{2h^2}+gh\right)\right)dx +\dot{c}\int^{x_+}_{x_-}pdx\\
    &=-q(x_+^-)p(x_+)+q(x_-^+)p(x_-^+)\\
    &-\rho_f\left(q(x_-^-)\left(\frac{q^2}{2h^2}+gh\right)(x_-^-)\right.\\
    &\left. -q(x_-^+)\left(\frac{q^2}{2h^2}+gh\right)(x_-^+)\right.\\
    &\left. +q(x^-_+)\left(\frac{q^2}{2h^2}+gh\right)(x_+^-)\right.\\
    &\left. -q(x^+_+)\left(\frac{q^2}{2h^2}+gh\right)(x_+^+)\right).
\end{align*}
Now, assuming that $q(x_-^-)=q(x_-^+)$ and $q(x_+^-)=q(x_+^+)$ one obtains that
\begin{align*}
    \dot{E}=0. 
\end{align*}
Hence, $q(x_-^-)=q(x_-^+)$ and $q(x_+^-)=q(x_+^+)$ will also be considered. Note that this together with continuity of $h$ implies by \eqref{continuity at -} and \eqref{continuity at +} that $p(x_-)=p(x_+)=0$.

\subsubsection{Example:}
Suppose the wetted surface is given by $c_w(t,x)=ax^2+c(t)$ with $a>0$. Then, the height of the fluid $h$ is a continuous quantity in the space variable $x$ by assumption. 

The equations of motion for this case are given by
\begin{align*}
    &\frac{\partial h}{\partial t}+\frac{\partial q}{\partial x}=0 \text{ for $x\in [-l,l]$},\\
    &\frac{\partial}{\partial t}\left(\frac{q}{h}\right)+\frac{\partial}{\partial x}\left(\frac{1}{2}\frac{q^2}{h^2}+gh\right)=0  \text{ for $x\in \mathcal{E}(t)$},\\
    &\frac{\partial}{\partial t}\left(\frac{q}{ax^2+c}\right)+\frac{\partial}{\partial x}\left(\frac{1}{2}\frac{q^2}{\left(ax^2+c\right)^2}+g\left(ax^2+c\right)+\frac{p}{\rho_f}\right)\\
    &=0  \text{ for $x\in \mathcal{I}(t)$,}\nonumber\\
    & h(t,x)=ax^2+c(t) \text{ for $x\in \mathcal{I}$},\\
    &M\ddot{c}=\int^{x_+}_{x_-}p-gM \\
    &\dot{x}_{+}(t)=\frac{\partial_th(t,x^+_+)-\dot{c}}{2ax_+-\partial_xh(t,x^+_+)}, \\
    &\dot{x}_{-}(t)=\frac{\partial_th(t,x^-_-)-\dot{c}}{2ax_--\partial_xh(t,x^-_-)}, \\
    &[q](x_-)=[q](x_+)=0,\label{continuity at -,new}\\
    &[h](x_-)=[h](x_+)=0,\\
    &p(x_+)=p(x_-)=0,\\
    &q(t,-l)=q(t,l)=0,
\end{align*}
where $[f](a)=f(a^+)-f(a^-)$.

\section{Conclusion}
It is possible to derive the equations of motions describing floating
rigid bodies in shallow waters using the Lagrangian formalism, which
also produces continuity conditions at the contact line $\Gamma(t)$ to
describe the evolution of the interior domain $\mathcal{I}(t)$.

Once the system of equations has been derived, the next step is to
investigate its well-posedness in order to establish existence,
uniqueness, and continuity on initial data of the solutions to the
equations. When the floating body has vertical walls and it is
constrained to move vertically, such results are available in
\cite{Mai:2019}. In our work, however, the interior domain also
evolves in time, which adds another layer of difficulty when analyzing
the equations. A natural improvement of the model includes allowing
the rigid body to move in the horizontal direction and to rotate,
also.

Future work includes also the extension of the Lagrangian formalism to
obtain the equations of motion of a floating rigid body in shallow
waters with a beam fixed on top. Then, besides the well-posedness of
the system, it is of interest to analyze the controllability
properties of such a system to see how to suppress vibrations of the
beam. Such a system is of high interest since it represents floating
wind turbines, the prime renewable energy source of the future.


\end{document}